\documentclass[aps,pra,twocolumn,floatfix,amsmath,superscriptaddress]{revtex4-1}

\usepackage{bm}
\usepackage{graphicx}
\usepackage{latexsym}
\usepackage{amssymb}
\usepackage{changes}
\usepackage{soul}
\usepackage{lineno}
\usepackage{xcolor}
\usepackage{verbatim}

\usepackage[version=4]{mhchem}

\usepackage{siunitx}
\DeclareSIUnit\torr{Torr}
\usepackage[
    colorlinks = true,         
    linkcolor  = blue,         
    citecolor  = blue,         
    urlcolor   = blue          
]{hyperref}

\usepackage{color}

\usepackage{soul}
\setstcolor{blue}

\newcommand{\Nhom}{N_{\rm BHD}}
\begin{document}

\title{Ultrafast Quantum Optics: Self-Homodyne Detection of Ultrashort Squeezed Coherent States with Carrier-Envelope Phase Control}

\author{Dina S. Eissa}

\affiliation{Department of Physics, Indiana University, Bloomington, Indiana 47405, USA}
\affiliation{IU Quantum Science and Engineering Center, Bloomington, Indiana 47405, USA}

\author{Amr Hossameldin}
\affiliation{Department of Physics, Indiana University, Bloomington, Indiana 47405, USA}
\affiliation{IU Quantum Science and Engineering Center, Bloomington, Indiana 47405, USA}

\author{Chen-Ting Liao}
\email{liao3@iu.edu}
\affiliation{Department of Physics, Indiana University, Bloomington, Indiana 47405, USA}
\affiliation{IU Quantum Science and Engineering Center, Bloomington, Indiana 47405, USA}

\date{\today}

\begin{abstract}

Squeezed coherent states of light have emerged as candidates for driving strong-field physics and attosecond science, yet their characterization demands control over the relative phase between the measured quadrature and the squeezing axis. Balanced homodyne detection (BHD) requires an external local oscillator (LO) closely mode-matched to the signal, which is a stringent condition for ultrashort pulses. In addition, adjusting the phase of such pulses with a pump–seed delay perturbs the pulse overlap, and hence the squeezing strength. Here, we introduce carrier-envelope phase (CEP) controlled self-homodyne detection (SHD) in a coherently seeded, degenerate, traveling-wave ultrafast optical parametric amplifier. Using the output mean field as an internal phase reference removes the need for an external LO, while varying the pump CEP rotates the squeezing axis at fixed overlap and constant squeezing strength. In a single-mode model, the shot-noise-normalized intensity-noise extrema over a pump-CEP scan determine both squeezing strength and detection efficiency in closed form, whereas a pump--seed delay scan biases both retrieved values. We quantify the discrepancy between delay and CEP scans in the few-cycle regime for both SHD and BHD. Therefore, CEP control decouples squeezing orientation from amplitude, enabling LO-free characterization and phase control of ultrashort squeezed coherent states.

\end{abstract}

\maketitle 

\section{Introduction}
\label{sec:introduction}
A squeezed state of light is a Gaussian state in which the quantum fluctuations of one field quadrature are suppressed below the shot-noise level at the expense of increased fluctuations in the conjugate quadrature~\cite{Stoler1970, Yuen1976, Slusher1985}. Squeezed light can be categorized into two primary families, distinguished by whether it carries a mean field. A squeezed vacuum state, characterized by a vanishing mean field, serves as a quantum resource in applications from gravitational-wave detection~\cite{Caves1981,Abadie2011,Aasi2013} to continuous-variable quantum computing~\cite{Lloyd1999,Menicucci2006}. In contrast, a squeezed coherent state, or displaced squeezed vacuum, combines a bright mean field with sub-shot-noise fluctuations in one quadrature. It is the relevant state whenever the squeezed light must itself carry a nonzero mean field, for example as the probe in quantum-enhanced sensing and imaging~\cite{Lawrie2019, Casacio2021}. Most of these squeezed-state applications operate at weak to moderate field strengths, where the squeezed light serves as a probe or a quantum resource.

Historically, quantum optics and strong-field physics developed as largely independent disciplines because they operated in opposite photon-number regimes. Quantum optics has dealt mainly with low-intensity light, down to the single-photon level, and with its non-classical correlations~\cite{Glauber1963, Kimble1977, Loudon2000}. By contrast, strong-field physics, together with the ultrafast optics that underpins it, have concentrated on intense ultrashort laser pulses, with peak intensities of $10^{13}$--$10^{14}$~W/cm$^2$ and above. In this case, a classical description of the field is usually sufficient to capture the essential physics of sub-cycle electron dynamics and highly nonlinear light--matter interactions~\cite{Keldysh1964, Corkum1993, Lewenstein1994}.  Two recent developments have brought the disciplines together~\cite{Stammer2025Colloquium}. First, high-harmonic generation (HHG) driven by conventional coherent laser pulses was predicted to generate non-classical light, including squeezed and entangled states~\cite{Gorlach2020, Stammer2024}, and experimental evidence of such non-classical correlations has been reported~\cite{Theidel2024}. Second, quantum light has itself been proposed to drive strong-field processes~\cite{Gorlach2023}. The first such driver was bright squeezed vacuum (BSV), a squeezed vacuum at high parametric gain with a macroscopic photon number and large photon-number fluctuations~\cite{Agafonov2010, Spasibko2017}, which has been used both to drive and to perturb HHG and strong-field ionization~\cite{Rasputnyi2024, Lemieux2025, Jiang2026}. Beyond BSV, squeezed coherent states have been investigated theoretically as strong-field drivers~\cite{EvenTzur2023, EvenTzur2024, Li2025}, as part of a broader effort at the interface of attosecond science and quantum optics~\cite{BorregoVarillas2026Roadmap}.

Squeezed coherent states are the natural output of a coherently seeded, phase-sensitive optical parametric amplifier (OPA) ~\cite[see, e.g.,][]{Levandovsky1999, Casacio2021, Terrasson2024}. They have also been generated with femtosecond pulses, where the switching between amplitude and phase squeezing has been controlled on attosecond timescales~\cite{Sennary2025, Zimmerman2025}. Characterizing such a state means determining both its squeezing strength $r$ and the orientation of its squeezing axis relative to the mean field, which remains challenging for ultrashort pulses. The standard method is BHD~\cite{LvovskyRaymer2009}, in which the signal (namely the squeezed light) is combined with an external LO in a beam splitter and the LO phase selects the measured quadrature [Fig.~\ref{fig:detection_schemes}(b)].  The LO must be matched to the signal field in its spatial, spectral, temporal, and polarization degrees of freedom, a requirement that becomes difficult to meet for few-cycle pulses~\cite{Wasilewski2006}, and the electronic detection bandwidth can further restrict quadrature-resolved measurements~\cite{Shaked2018}. Balanced photodetectors designed for the extreme-ultraviolet (EUV) and soft x-ray wavelengths from HHG have recently been developed~\cite{Ryger2026Wideband}, but a matched LO is even harder to provide at those wavelengths. 

An external LO can be avoided by using a phase-sensitive amplifier as the measuring device, with its pump as the phase reference~\cite{Shaked2018, Nehra2022, Kalash2023, Williams2025}. This approach has so far been applied mainly to squeezed vacuum, and it requires an additional pumped nonlinear stage with low loss between the source and the amplifier. A degenerate, traveling-wave ultrafast OPA needs neither an external LO nor an additional nonlinear stage: it allows for a \textit{self-homodyne} configuration, provided that the relative phase between the seed pulse and the pump pulse is stable, well-defined, and controllable [Fig.~\ref{fig:detection_schemes}(a)]. In an OPA, the pump and seed pulses propagate co-linearly through a nonlinear medium, such as a non-centrosymmetric crystal with second-order nonlinear susceptibility $\chi^2$, and the output signal pulse is a squeezed coherent state whose displacement originates from the seed. The mean field of the output thus serves as a built-in phase reference for the quantum fluctuations in the same mode. Direct intensity-noise detection thus measures the quadrature along the mean field displacement, without a separately generated LO~\cite{Levandovsky1999}. This configuration has been implemented with picosecond pulses in single-pass amplifiers~\cite{Casacio2021, Terrasson2024}, and a related self-referenced measurement has been reported for four-wave mixing in a two-level system~\cite{Carvalho2026}. In these experiments, the relative phase is set to the point of maximum de-amplification; scanning it instead gives access to both extrema of the noise, from which the squeezing strength and the effective detection efficiency can be obtained together, as is routinely done in BHD. Such a scan requires control of the relative phase between the pump and the seed. For long pulses, this phase can be set or scanned through the pump--seed delay with negligible effect on the pulse overlap. Related work with femtosecond pulses has demonstrated attosecond-scale control of squeezed coherent light using a sub-cycle delay and frequency-resolved BHD~\cite{Zimmerman2025}. As the pulses approach the few-cycle regime, a delay of a fraction of an optical cycle becomes an appreciable fraction of the pulse duration.  Thus, it shifts the temporal overlap of the pump and the seed, resulting in unwanted changes of the squeezing strength and the squeezing axis. The magnitude of this effect and its impact on a measurement that relies on a phase scan have yet to be quantified. 

The CEP of the pump pulse offers an alternative control knob. The CEP is the phase of the optical carrier relative to the peak of the pulse envelope, which can be stabilized and controlled~\cite{Jones2000}.  For few-cycle pulses, it determines the shape of the electric field itself,  making it a central control knob in few-cycle and strong-field physics experiments~\cite{KrauszIvanov2009}. In a coherently seeded, degenerate OPA, a shift of the pump CEP changes the phase of the parametric interaction while leaving the pump--seed overlap unchanged. It therefore rotates the squeezing axis without altering the squeezing strength, and allows phase-resolved SHD at fixed temporal overlap. In this work, we present a single-mode theory of CEP-controlled SHD in a coherently seeded, traveling-wave, ultrafast OPA. We derive the CEP-dependent squeezing phase and the intensity-noise signal, taking into account the phase-sensitive evolution of the output displacement. Within the fixed-envelope approximation, a full CEP scan samples both the squeezed and anti-squeezed quadratures at fixed pump--seed overlap, so that the squeezing strength and the detection efficiency follow from the intensity-noise extrema without an external LO. We then compare the CEP scan with a pump--seed delay scan and show that the two are physically distinct: a delay changes the squeezing strength while rotating the squeezed state, whereas a pump-CEP scan rotates the squeezing axis at fixed squeezing strength while modifying the magnitude and phase of the output displacement. We quantify the resulting difference as the pulses approach the few-cycle regime.

The paper is organized as follows. Section~\ref{sec:theory} develops the single-mode theory and derives the CEP dependence of the squeezing phase and the squeezed coherent output state. Section~\ref{sec:ideal} derives the SHD signal of a CEP scan, from which the squeezing strength and detection efficiency can be retrieved. Section~\ref{sec:delay} develops the delay-scan model and compares it with the CEP scan for both SHD and BHD methods, showing that the CEP acts as a phase control knob at fixed overlap. Section~\ref{sec:conclusion} summarizes the results. The appendices test the rotating-wave approximation (RWA), detail the BHD model, give the pulse-duration-dependent delay-scan deviation or measurement errors, and show conjugate-quadrature, shot-noise-normalized variances of SHD and BHD.

\section{Theoretical Framework}
\label{sec:theory}

\subsection{Interaction Hamiltonian and CEP dependence of the squeezing phase}
\label{subsec:Hamiltonian}

\begin{figure*}[tbh]
  \centering
  \includegraphics[width=1\linewidth]{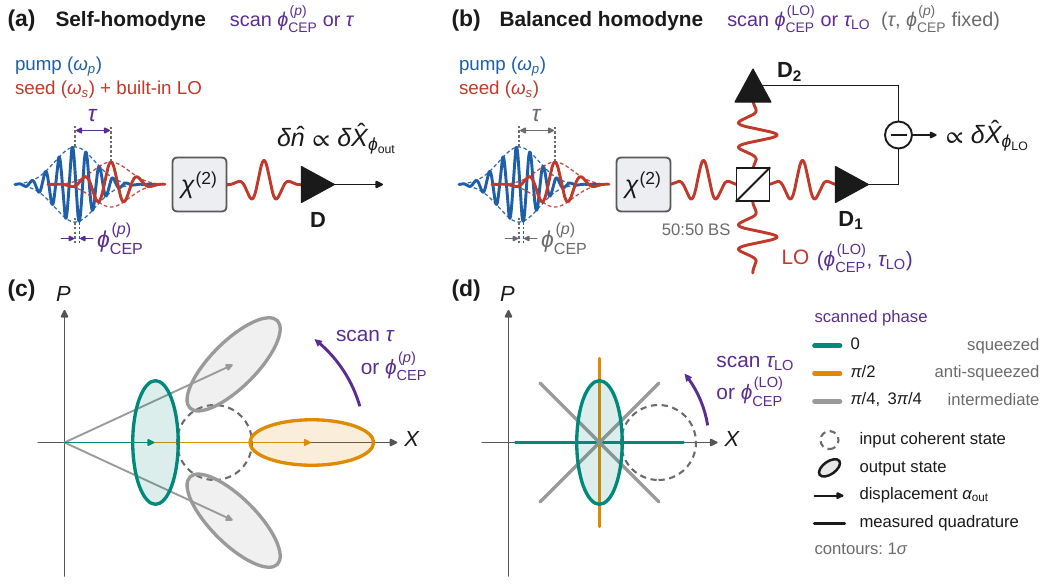}
 \caption{SHD versus BHD of a squeezed coherent state generated in a degenerate, traveling-wave OPA. Scanned quantities are drawn in purple and fixed ones in gray. (a)~SHD: A bright coherent seed pulse, which serves as a built-in local oscillator (LO), propagates collinearly with a CEP-stable pump pulse, phase-locked to the seed through a nonlinear crystal. A single detector (D) measuring the intensity fluctuation $\delta\hat n$ , which directly measures the quadrature fluctuation $\delta\hat X_{\phi_{\rm out}}$. The scan parameter is the pump CEP $\phi_{\rm CEP}^{(p)}$ (Sec.~\ref{sec:ideal} A) or the pump--seed delay $\tau$ (Sec.~\ref{sec:delay}). (b)~BHD: The OPA output, generated at fixed $\tau$ and $\phi_{\rm CEP}^{(p)}$, is combined with an external LO on a 50:50 beam splitter, and the photon-number difference of detectors $\mathrm{D}_1$ and $\mathrm{D}_2$, $\delta\hat n_- \equiv \delta\hat n_1-\delta\hat n_2$, measures the quadrature fluctuation $\delta\hat X_{\phi_{\rm LO}}$. The scan parameter is the LO CEP $\phi_{\rm CEP}^{(\rm LO)}$ or the LO delay $\tau_{\rm LO}$. (c,d)~Phase-space pictures, with horizontal and vertical axes given by the quadratures $\hat X\equiv\hat X_{\varphi=0}$ and $\hat P\equiv\hat X_{\varphi=\pi/2}$ of Eq.~(\ref{eq:quadrature_def}), respectively. (c)~Phase-space picture of SHD ($r=0.5$, $|\alpha_{\rm in}|=2$, $1\sigma$ (standard deviation) contours).  The scan rotates the squeezing ellipse together with the output displacement $\alpha_{\rm out}$ (arrows), so that direct intensity detection sweeps through the squeezed and anti-squeezed maximums. The dashed circle is the input coherent state. (d)~Phase-space picture of BHD. The scan rotates the measured quadrature axis (lines) while the squeezing ellipse stays fixed. Colors give the scanned phase relative to the squeezing axis, $\phi_{\rm in}-\theta/2$ in (c) and $D_{\rm hom}$ in (d). }
  \label{fig:detection_schemes}
\end{figure*}

We consider a coherently seeded, single-pass, traveling-wave OPA driven by a CEP-stable ultrashort pump laser pulse [Fig.~\ref{fig:detection_schemes}(a)]. The pump and signal fields have carrier angular frequencies \(\omega_p\) and \(\omega_s\), respectively, and we treat the degenerate case \(\omega_p=2\omega_s\). The pump is treated as a classical, undepleted electric field, while the seeded signal mode is treated quantum mechanically. At the OPA input, the signal mode is prepared in a coherent state \(\lvert\alpha_{\mathrm{in}}\rangle\). After the parametric interaction inside the OPA, it emerges as a squeezed coherent state. Throughout this work, we adopt a single-mode description of the coherently seeded and detected signal field. The operator \(\hat a\), satisfying \([\hat a,\hat a^\dagger]=1\), represents the selected single spatiotemporal mode wavepacket. Finite pulse duration, pump--seed time delay, and group-velocity mismatch (GVM) are retained through the effective coupling of the mode, while orthogonal modes and frequency-dependent squeezing phases are neglected. 

Let $u_p(\mathbf r)$ and $u_s(\mathbf r)$ denote the fixed spatial mode functions of the pump and signal, respectively, including their transverse profiles and propagation phases, and let $f_s(t)$ denote the normalized temporal mode function of the selected signal wavepacket, with $\int_{-\infty}^{+\infty}dt\,|f_s(t)|^2=1$. We define the laboratory time origin such that the pump envelope center reaches the entrance surface of the nonlinear crystal ($z=0$) at $t=0$. The \textit{entrance-face} envelope delay $\tau$ is then the time at which the signal envelope center reaches $z=0$, so that $\tau>0$ corresponds to the signal arriving after the pump. The electric fields of the linearly polarized, collinearly propagating signal and pump fields are written as

\begin{align}
\hat E_s(\mathbf r,t)
&=
\mathcal E_s
u_s(\mathbf r)
f_s\!\left(t-\tau-k_s'z\right)
\hat a\, e^{-i\omega_st}
+\mathrm{H.c.},
\label{eq:signal_field}
\\[0.4em]
E_p(\mathbf r,t)
&=
\frac{1}{2}
A_p\!\left(t-k_p'z\right)
u_p(\mathbf r)
e^{-i(\omega_pt-\phi_{\mathrm{CEP}}^{(p)})}
+\mathrm{c.c.}
\label{eq:pump_field}
\end{align}

Writing $\mathbf r=(\mathbf r_\perp,z)$, where $\mathbf r_\perp$ denotes the transverse coordinates, we decompose the spatial mode functions as $u_j(\mathbf r)=\bar u_j(\mathbf r_\perp,z)e^{ik_jz}$, where $j=p$ and $j=s$ label the pump and signal, respectively. The slowly varying function $\bar u_j(\mathbf r_\perp,z)$ contains the transverse mode profile and paraxial phase, while $e^{ik_jz}$ describes the longitudinal carrier-phase accumulation. Here, $k_j$ is the carrier wave number and $k_j'=1/v_{g,j}$ is the inverse group velocity, so the factor $k_j' z$ in the envelope arguments describes the envelope group delay. The constant \(\mathcal E_s = \sqrt{\hbar\omega_s/(2\epsilon_0 V)}\) is the vacuum field amplitude of the selected signal spatiotemporal mode, where $V$ is the quantization volume. The coherent seed is specified by $\lvert\alpha_{\mathrm{in}}\rangle$, with $\alpha_{\mathrm{in}}(\tau)=|\alpha_{\mathrm{in}}|e^{i\phi_{\mathrm{in}}(\tau)}$. In the phase convention of Eq.~\eqref{eq:signal_field}, $\phi_{\mathrm{in}}(\tau)
=\omega_s\tau+\phi_{\mathrm{CEP}}^{(s)}$ is the total seed carrier phase at the crystal entrance, where $\phi_{\mathrm{CEP}}^{(s)}$ is the seed CEP, held fixed throughout this work. The mean positive-frequency seed field is therefore proportional to $f_s(t-\tau)\,e^{-i[\omega_s(t-\tau)-\phi_{\mathrm{CEP}}^{(s)}]}$ at $z=0$, making the seed CEP explicit. $A_p(t)$ is the real pump-field envelope. We set $\phi_{\mathrm{CEP}}^{(s)}$ to zero, so the total relative phase of the pump-seed at the crystal entrance is the pump CEP, $\phi_{\mathrm{CEP}}^{(p)}$, which serves as the control parameter that we will vary when scanning.

Here we work in the fixed-envelope approximation where the pump and signal envelopes propagate rigidly at their respective group velocities, and group-velocity dispersion and higher-order dispersion are neglected. Dispersive pulse reshaping can modify the effective squeezing strength, but at a fixed envelope delay, this modification is independent of the pump CEP. Accordingly, we absorb this contribution into the reference squeezing strength $r_0$, taken as a fixed effective parameter. We contrast CEP scans, which maintain the pump–seed temporal overlap, with delay scans, which modify it.

We take the pump and signal to be transform-limited Gaussian pulses, with real envelopes $A_p(t)$ and $f_s(t)$ whose intensity profiles have pulse durations $\Delta t_p$ and $\Delta t_s$, respectively. Substituting the field expressions of Eqs.~\eqref{eq:signal_field} and \eqref{eq:pump_field} into the second-order nonlinear interaction, which is proportional to $E_p\hat E_s^{2}$, gives the interaction-picture Hamiltonian
\begin{equation}
\hat H_I(t;\tau)
=
-\hbar\left[
B\,\hat a^{\dagger 2}
+B^*\hat a^2
+D\,(2\hat a^\dagger\hat a+1)
\right],
\label{eq:HI_full}
\end{equation}
with coefficients $B(t;\tau)$ and $D(t;\tau)$ given in Appendix~\ref{app:beyond_rwa}.  Besides the pair creation and annihilation terms, which generate the squeezing, Eq.~\eqref{eq:HI_full} contains a counter-rotating pair term oscillating at $2\omega_p$ and a photon-number-conserving term, proportional to $\hat a^\dagger\hat a$ and oscillating at $\omega_p$, which generates a rotation in phase space. The RWA neglects these oscillating contributions. Because its validity is not guaranteed \textit{a priori} for few-cycle pulses, we test it in the Appendix~\ref{app:beyond_rwa}; we found that the corrections to be negligible for the parameters considered here. Retaining only the the pair creation and annihilation terms then gives
\begin{align}
\hat H_{\mathrm{int}}(t;\tau)
&=
-\hbar g(t;\tau)
\left(
e^{i\phi_{\mathrm{CEP}}^{(p)}}\hat a^{\dagger 2}
+
e^{-i\phi_{\mathrm{CEP}}^{(p)}}\hat a^2
\right),
\label{eq:Hint}
\end{align}
where

\begin{align}
g (t;\tau)
&=
\mathcal E_s^2
\int_0^L dz\,\kappa(z)
A_p\!\left(t-\frac{z}{v_{g,p}}\right)
\left|
f_s\!\left(
t-\tau-\frac{z}{v_{g,s}}
\right)
\right|^2 ,
\label{eq:instantaneous_coupling}
\end{align}
and $L$ is the nonlinear crystal length in the OPA. Here, $\kappa(z)$ is the effective nonlinear coupling, including the nonlinear susceptibility and the spatial and polarization mode overlap. Without loss of generality, it is assumed that the interaction is perfectly phase matched with $\Delta k = k_p - 2k_s = 0$, and for uniform coupling, we take $\kappa(z)=\kappa$. We choose the overall phase of the signal mode such that $\kappa$ is real and positive, and we define the coherent seed amplitude according to the same phase convention. This choice absorbs the constant phase of $\kappa$, which includes both pump and signal contributions. Since $\kappa$, $\mathcal{E}_s$, $A_p$, and $f_s$ are all real, $g(t;\tau)$ is real. The terms proportional to $\hat a^{\dagger 2}$ and $\hat a^2$ describe the creation and annihilation of signal-photon pairs, respectively, in three-wave mixing process~\cite{MollowGlauber1967,Yuen1976}. Because $g(t;\tau)$ is real and $\phi_{\mathrm{CEP}}^{(p)}$ is constant throughout the pulse, the RWA Hamiltonian commutes with itself at different times. Defining the time-integrated coupling as $G(\tau)\equiv\int_{-\infty}^{+\infty}dt\,g(t;\tau)$, the evolution operator becomes

\begin{equation}
\hat U(\tau)
=
\exp\left[
iG(\tau)
\left(
e^{i\phi_{\mathrm{CEP}}^{(p)}}\hat a^{\dagger 2}
+
e^{-i\phi_{\mathrm{CEP}}^{(p)}}\hat a^2
\right)
\right].
\label{eq:U_explicit}
\end{equation}
For uniform coupling, the transformation to the pump retarded-time coordinate gives
\begin{align}
G(\tau)
&=
\kappa\mathcal E_s^2
\int_0^L dz
\int_{-\infty}^{+\infty}dt\,
A_p(t)
\left|
f_s\!\left(
t-\tau-\mathrm{GVM}\,z
\right)
\right|^2 ,
\label{eq:integrated_coupling_retarded}
\end{align}
   where $\mathrm{GVM}\equiv 1/v_{g,s}-1/v_{g,p}$ is the signal--pump group-velocity mismatch. This propagation-integrated overlap is used in the delay-scan method (Section~\ref{sec:delay}). We then adopt the single-mode squeezing-operator convention commonly used in quantum optics \cite{Loudon2000}, which reads
\begin{equation}
\hat S(\xi)
=
\exp\left[
\frac{1}{2}
\left(
\xi^*\hat a^2
-
\xi\hat a^{\dagger 2}
\right)
\right],
\qquad
\xi=re^{i\theta},
\label{eq:squeeze_operator}
\end{equation}
where $r$ is the squeezing strength and $\theta$ is the squeezing phase. Comparison with Eq.~\eqref{eq:U_explicit} gives 
\begin{equation}
\begin{aligned} 
\xi = \xi(\tau,\phi_{\mathrm{CEP}}^{(p)})
&= re^{i\theta} \\
& = 
-2iG(\tau)e^{i\phi_{\mathrm{CEP}}^{(p)}}=2G (\tau)e^{i(\phi_{\mathrm{CEP}}^{(p)}-\pi/2)}.
\label{eq:xi}
\end{aligned} 
\end{equation}
Equation~\eqref{eq:xi} provides a direct mapping between the few-cycle pump parameters and the conventional squeezing parameters: the pump--seed overlap sets the squeezing strength, while the pump CEP sets the squeezing phase. Since $G(\tau)>0$, the
squeezing strength and squeezing phase are \begin{equation}
r(\tau)=2G(\tau),\qquad \theta=\phi_{\mathrm{CEP}}^{(p)}-\pi/2,
\label{eq:r_theta}
\end{equation}
where the $-\pi/2$ offset arises from matching Eq.~\eqref{eq:U_explicit} to the
squeezing-operator convention of Eq.~\eqref{eq:squeeze_operator}. Because $\hat S(\xi)$ contains $\hat a^2$ and $\hat a^{\dagger 2}$, rotating phase space by an angle $\varphi$ shifts the squeezing phase by $2\varphi$; equivalently, $\hat S(re^{i\theta})$ is the real squeezer $\hat S(r)$ rotated by $\theta/2$. The squeezed quadrature therefore lies at the angle
\begin{equation}
\frac{\theta}{2}
=
\frac{\phi_{\mathrm{CEP}}^{(p)}}{2}-\frac{\pi}{4}
\pmod{\pi}.
\label{eq:squeezing_axis}
\end{equation}
At fixed entrance-face delay $\tau$, scanning the pump CEP thus rotates the squeezing axis by $\delta\phi_{\mathrm{CEP}}^{(p)}/2$, while $G(\tau)$, and hence $r(\tau)$, remain unchanged within the present approximations. This phase--strength decoupling forms the basis of our CEP-based SHD method.

\subsection{\label{subsec:output_state}  Bogoliubov transformation and output states}
We take the input signal mode to be in a coherent state $\lvert\alpha_{\rm in}\rangle$ defined in Sec.~\ref{subsec:Hamiltonian} and write
\begin{equation}
\hat a_{\rm in}
=
\alpha_{\rm in}
+
\delta\hat a_{\rm in},
\qquad
\langle\delta\hat a_{\rm in}\rangle=0,
\label{eq:ain_decomposition}
\end{equation}
where $\alpha_{\text{in}}$ carries the bright coherent seed and $\delta\hat a_{\rm in}$ contains vacuum fluctuations with zero mean. The process inside the nonlinear crystal can be described by applying the squeezing operator to the input mode in the Heisenberg picture, $\hat a_{\rm out} = \hat S^\dagger(\xi)\,\hat a_{\rm in}\,\hat S(\xi)$, which gives the Bogoliubov transformation 
\begin{equation}
\hat a_{\rm out}
=
\hat a_{\rm in}\cosh r
-
e^{i\theta}\hat a_{\rm in}^{\dagger}\sinh r.
\label{eq:bogoliubov}
\end{equation}
Substituting Eq.~\eqref{eq:ain_decomposition}, the output operator may be written as \(\hat a_{\rm out}=\alpha_{\rm out}+\delta\hat a_{\rm out}\), where
\begin{align}
\alpha_{\rm out}
&=
\alpha_{\rm in}\cosh r
-
e^{i\theta}\alpha_{\rm in}^{*}\sinh r,
\label{eq:alpha_out}
\\
\delta\hat a_{\rm out}
&=
\delta\hat a_{\rm in}\cosh r
-
e^{i\theta}\delta\hat a_{\rm in}^{\dagger}\sinh r.
\label{eq:delta_a_out}
\end{align}
Therefore, the output is a squeezed coherent state, with the coherent seed providing the displacement. The output displacement can be rewritten as follows
\begin{equation}
\begin{aligned} 
\alpha_{\rm out}
&=  |\alpha_{\text{in}}|e^{i\theta/2}\left[e^{i(\phi_{\rm in}-\frac{\theta}{2})}\cosh r - e^{-i(\phi_{\rm in}-\frac{\theta}{2})}\sinh r\right] \\
&=  
|\alpha_{\text{in}}|e^{i\theta/2}
\left[
e^{-r}\cos (\phi_{\rm in}-\frac{\theta}{2})
+
i e^r\sin (\phi_{\rm in}-\frac{\theta}{2})
\right].
\label{eq:alpha_out_factored}
\end{aligned} 
\end{equation}
 Defining $\alpha_{\rm out}=|\alpha_{\rm out}|e^{i\phi_{\rm out}}$ , the output  phase may be written as 

\begin{equation}
\phi_{\rm out}
=
\frac{\theta}{2}
+
\arg\!\left\{
e^{-r}\cos\!\left(\phi_{\rm in}-\frac{\theta}{2}\right)
+ i e^{r}\sin\!\left(\phi_{\rm in}-\frac{\theta}{2}\right)
\right\}.
\label{eq:phi_out}
\end{equation}

 For a sufficiently bright output displacement (see Sec~\ref{SHD_method}), the coherent mean field acts as a built-in LO. Its phase $\phi_{\rm out}$ selects the quadrature probed by direct intensity fluctuations. Unlike an external LO in BHD, whose phase is set independently, this phase is set by the same parametric interaction that produces the squeezing, which is the key to our SHD method. The two methods are contrasted in phase space in Figs.~\ref{fig:detection_schemes}(c) and \ref{fig:detection_schemes}(d). We define the quadrature operator at angle $\varphi$ as
\begin{equation}
\hat X_\varphi\equiv\frac{1}{2}\left(\hat a\,e^{-i\varphi}+\hat a^\dagger e^{i\varphi}\right),
\label{eq:quadrature_def}
\end{equation}
with $\hat X\equiv\hat X_{\varphi=0}$ and $\hat P\equiv\hat X_{\varphi=\pi/2}$, so that a coherent state $|\alpha\rangle$ is centered at $(X,P)=(\mathrm{Re}\,\alpha,\mathrm{Im}\,\alpha)$ and every quadrature has variance $1/4$. The output state is centered at a distance $|\alpha_{\rm out}|$ from the origin, and its noise ellipse has standard deviations $e^{-r}/2$ along the squeezing axis $\theta/2$ and $e^{r}/2$ perpendicular to it. In SHD [Fig.~\ref{fig:detection_schemes}(c)], scanning the pump CEP changes both the squeezing-axis orientation and the output displacement, thereby varying their relative angle. By Eq.~\eqref{eq:alpha_out}, the displacement is also deamplified to $|\alpha_{\rm in}|e^{-r}$ when it lies along the squeezed quadrature, $\phi_{\rm in}-\theta/2=0$, and amplified to $|\alpha_{\rm in}|e^{r}$ when it lies along the anti-squeezed quadrature, $\phi_{\rm in}-\theta/2=\pi/2$. The panel is drawn for a small seed amplitude for visibility; in the bright-seed regime considered below, the displacement is much larger than the noise ellipse. In BHD [Fig.~\ref{fig:detection_schemes}(d)], the state is fixed and the external LO selects the measured quadrature.

\section{CEP-scan-based SHD and BHD}  
\label{sec:ideal}
\begin{figure*}[t]
\centering
\includegraphics[width= 0.7 \textwidth]{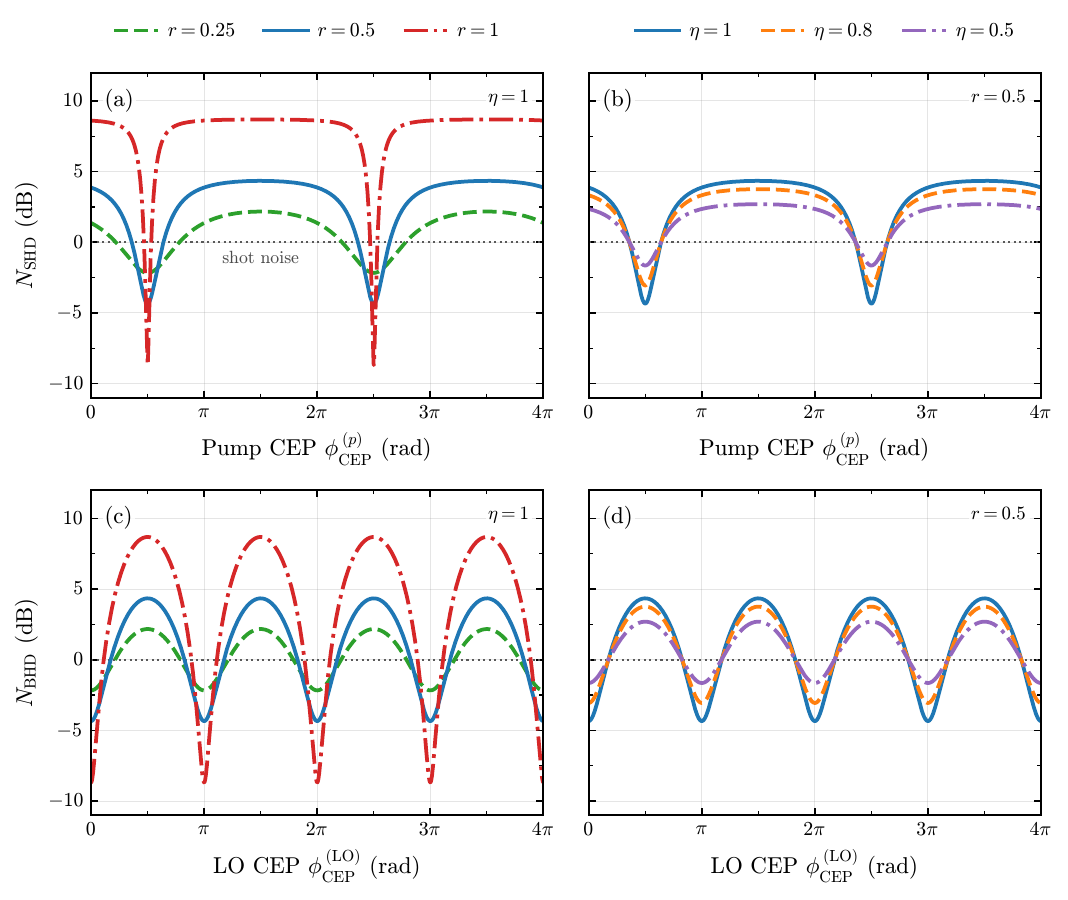}
\caption{Comparison of shot-noise-normalized photon-number variance in the SHD (top row) and the BHD (bottom row) CEP scan methods. (a),(c)~Dependence on the squeezing strength, $r = 0.25$, $0.5$, and $1$, at ideal detection efficiency $\eta = 1$. (b),(d)~Dependence on the detection efficiency, $\eta = 0.5$, $0.8$, and $1$, at a fixed $r = 0.5$. Panels (a) and (b) use the seed phase $\phi_{\rm in} = 0$; panels (c) and (d) use $D_0 = 0$. In all panels, the dotted line marks the shot-noise level.}
\label{fig:noise_cep}
\end{figure*}
\subsection{SHD method}
\label{SHD_method}
In this section, we show how a pump-CEP scan can be used to retrieve the squeezing parameters in a SHD protocol, where the coherent seed serves as an internal phase reference. Our primary observable is the shot-noise-normalized photon-number variance, $N_{\rm SHD}$, which directly measures the intensity noise of the output signal. This approach requires only direct intensity detection with a single photodetector, avoiding the complexity of BHD.  Throughout this section, a CEP scan refers to varying only the pump CEP $\phi_{\mathrm{CEP}}^{(p)}$, while $r$ and $\phi_{\rm in}$ remain fixed.

The photon-number operator and its fluctuation are \(\hat n=\hat a_{\rm out}^\dagger\hat a_{\rm out}\) and \(\delta\hat n=\hat n-\langle\hat n\rangle\), respectively. In the bright-seed regime, where $|\alpha_{\rm in}|^2 \gg \tfrac{1}{2}e^{4r}\sinh^2(2r)$, the contribution of the quadratic field-fluctuation term to the photon-number variance is negligible throughout the CEP scan. The photon-number fluctuation can therefore be linearized as
\begin{equation}
\delta\hat n
\simeq
\alpha_{\rm out}^*\delta\hat a_{\rm out}
+\alpha_{\rm out}\delta\hat a_{\rm out}^\dagger
=2|\alpha_{\rm out}|\,\delta\hat X_{\phi_{\rm out}},
\label{eq:dn_linearized}
\end{equation}

where $\delta\hat X_\varphi=\hat X_\varphi-\langle\hat X_\varphi\rangle$ is the fluctuation of the output quadrature of Eq.~\eqref{eq:quadrature_def} at a general angle $\varphi$. Equation~\eqref{eq:dn_linearized} is central to the SHD readout. In the bright-seed regime, direct photon-number fluctuations are proportional to the quadrature fluctuations selected by the output displacement phase \(\varphi=\phi_{\rm out}\). The coherent displacement therefore provides the internal phase reference that enables quadrature-sensitive direct detection. We define the self-homodyne angle
\begin{equation}
\Delta=\Delta(\phi_{\mathrm{CEP}}^{(p)}, r)\equiv\phi_{\rm out}-\frac{\theta}{2},
\label{eq:Delta_CEP}
\end{equation}
which is the angle between the quadrature selected by the output displacement and the squeezing axis, and which depends on $\phi_{\mathrm{CEP}}^{(p)}$ through $\theta$. Evaluating the variance of the output quadrature fluctuations at $\varphi=\phi_{\rm out}$ gives
\begin{equation}
\begin{aligned}
\operatorname{Var}(\delta\hat X_{\phi_{\rm out}})
&=
\frac{1}{4}\Big(
e^{-2r}\cos^2\Delta
+
e^{2r}\sin^2\Delta
\Big).
\end{aligned}
\label{eq:Xvar}
\end{equation}
By Eq.~\eqref{eq:dn_linearized}, the photon-number variance is $\langle(\delta\hat n)^2\rangle=4|\alpha_{\rm out}|^2
\operatorname{Var}(\delta\hat X_{\phi_{\rm out}})$. We normalize it to the shot-noise level, the photon-number variance of a coherent state with the same mean photon number as the output signal at each CEP setting. Since this variance equals the mean, $\langle\hat n\rangle=|\alpha_{\rm out}|^2+\sinh^2r
\simeq|\alpha_{\rm out}|^2$ in the bright-seed regime, the shot-noise-normalized photon-number variance in SHD is
\begin{equation}
N_{\rm SHD}
\equiv
\frac{\langle(\delta\hat n)^2\rangle}{\langle\hat n\rangle}
=
e^{-2r}\cos^2\Delta+e^{2r}\sin^2\Delta\qquad(\eta=1).
\label{eq:N_SNL}
\end{equation}
A finite detection efficiency, $0\le\eta\le1$, is included through the standard beam-splitter loss model, which gives

\begin{equation}
N_{\rm SHD}=(1-\eta)+\eta\left(e^{-2r}\cos^2\Delta+e^{2r}\sin^2\Delta\right).
\label{eq:N_SNL_eta}
\end{equation}

Equation~\eqref{eq:N_SNL_eta} is our main result, which enables CEP-scan-based SHD to retrieve the squeezing parameters by measuring the photon-number variance directly. Since the output mean field probes the quantum fluctuations in its own spatiotemporal mode, it serves as an internal phase reference, avoiding the stringent mode matching that an external LO requires for ultrashort pulses. A full $2\pi$ scan of the pump CEP sweeps the measured quadrature through both the squeezed and anti-squeezed axes. The shot-noise-normalized variance therefore attains a minimum and a maximum over the scan, reached at $\Delta = 0$ and $\Delta = \pi/2$, respectively, 
\begin{equation}
\begin{aligned}
N_{\rm SHD}^{\min}&=(1-\eta)+\eta e^{-2r},\\
N_{\rm SHD}^{\max}&=(1-\eta)+\eta e^{2r}.
\end{aligned}
\label{eq:extrema_CEP}
\end{equation}
A similar approach has been employed in BHD experiments to infer the initial squeezing strength and overall efficiency from the measured squeezed and anti-squeezed quadrature variances~\cite{Ulanov2025}. As a result, the inferred squeezing strength $r_{\rm inf}$ and the inferred detection efficiency $\eta_{\rm inf}$ can be retrieved from the measured extrema as
\begin{equation}
\begin{aligned}
r_{\rm inf}&=\frac{1}{2}\ln\!\left(
\frac{N_{\rm SHD}^{\max}-1}{1-N_{\rm SHD}^{\min}}\right),\\
\eta_{\rm inf}&=
\frac{(N_{\rm SHD}^{\max}-1)(1-N_{\rm SHD}^{\min})}
{N_{\rm SHD}^{\max}+N_{\rm SHD}^{\min}-2}.
\end{aligned}
\label{eq:inversion}
\end{equation}

Figures~\ref{fig:noise_cep}(a) and~\ref{fig:noise_cep}(b) show the resulting shot-noise-normalized variance, comparing CEP-scan-based SHD and LO-scan-based BHD methods. As shown in  Fig.~\ref{fig:noise_cep}(a), the broad, nearly flat regions and comparatively sharp dips of $N_{\rm SHD}$ arise from the nonlinear dependence of $\Delta$ on the relative phase $(\phi_{\rm in}-\theta/2)$.
The nearly flat regions observed in CEP-scan-based SHD, distinct from the standard BHD method in\ref{fig:noise_cep}(c), are explained as follows. Equation~\eqref{eq:Delta_CEP} can be written as $\Delta=\arctan\!\left(e^{2r}\tan (\phi_{\rm in}-\theta/2)\right)$, so that $\Delta=0$ at $(\phi_{\rm in}-\theta/2)=0$, $\Delta=\pi/2$ at $(\phi_{\rm in}-\theta/2)=\pi/2$, and $\Delta\to (\phi_{\rm in}-\theta/2)$ as $r\to0$. For intermediate $(\phi_{\rm in}-\theta/2)$, the factor $e^{2r}$ pulls $\Delta$ toward $\pm\pi/2$. Phase-sensitive amplification therefore keeps the output displacement close to the anti-squeezed axis over most of the scan, and the detected quadrature swings through the squeezing axis only over a narrow range of pump CEP near $\phi_{\rm in}-\theta/2=0$, which can also be visualized in Fig.~\ref{fig:detection_schemes}(c). 

The coherent seed is essential for quadrature-sensitive direct detection. The photon-number fluctuation contains terms linear and quadratic in the field fluctuations. In the bright-seed regime, the linear terms dominate and give the quadrature-to-intensity mapping of Eq.~\eqref{eq:dn_linearized}. For an unseeded BSV, $\alpha_{\rm out}=\langle\hat a_{\rm out}\rangle=0$, so the linear terms vanish and only the quadratic photon-number fluctuations remain. For a single-mode, $\langle\hat n\rangle_{\rm BSV}=\sinh^2 r$ and $\operatorname{Var}(\hat n_{\rm BSV})=2\sinh^2 r\cosh^2 r$, both of which are independent of the squeezing phase. Direct photon-number detection of BSV is therefore insensitive to CEP-induced rotations of the squeezing ellipse. 

\subsection{BHD method}

For comparison, we examine BHD of the same squeezed coherent signal with a strong external LO (typically 3–6 orders of magnitude brighter than the signal) at phase $\phi_{\rm LO}$ [Fig.~\ref{fig:detection_schemes}(b)].  The signal squeezing strength $r$, its squeezing-axis angle $\theta/2$, and its temporal envelope are fixed, and the photon-number difference measures the quadrature fluctuation $\delta\hat X_{\phi_{\rm LO}}$. In the strong-LO limit, the fluctuation of the photon-number difference recorded by detectors $D_1$ and $D_2$ at the outputs of a 50:50 beam splitter is
\begin{equation}
\delta\hat n_- \equiv \delta\hat n_1-\delta\hat n_2
\simeq 2\beta_0\,\delta\hat X_{\phi_{\rm LO}},
\label{eq:hom_difference}
\end{equation}
where $\hat n_1$ and $\hat n_2$ are the photon-number operators at $D_1$ and $D_2$, $\beta_0$ is the magnitude of the LO coherent amplitude, and the fixed beam-splitter phase is absorbed into $\phi_{\rm LO}$.
 
 Equation~\eqref{eq:hom_difference} is the BHD analog of Eq.~\eqref{eq:dn_linearized}. In SHD, the measured quadrature is set by $\phi_{\rm out}$, which follows the phase-sensitive OPA evolution, whereas in BHD the LO phase can be chosen independently without changing the prepared signal state. The angle between the measured quadrature and the squeezing axis is
\begin{equation}
D_{\rm hom}=\phi_{\rm LO}-\frac{\theta}{2},
\label{eq:D_hom}
\end{equation}
and the shot-noise-normalized photon-number difference variance is
\begin{equation}
\Nhom=(1-\eta_{\rm eff})
+\eta_{\rm eff}\left[e^{-2r}\cos^2D_{\rm hom}+e^{2r}\sin^2D_{\rm hom}\right],
\label{eq:N_hom}
\end{equation}
where the effective detection efficiency $\eta_{\rm eff}$ includes the LO--signal mode overlap that is generally different from  $\eta$ (see Appendix~\ref{app:bhd}). In BHD, the LO only measures the part of the signal that overlaps with it, so any mismatch acts as an extra loss. $\eta_{\rm eff}$ includes both effects. If the LO is perfectly matched, $\eta_{\rm eff} = \eta$. SHD doesn't have this extra loss because the signal acts as its own LO. Scanning the LO CEP at fixed LO--signal delay $\tau_{\rm LO}$, defined as positive for an LO arriving after the signal, leaves the overlap unchanged and shifts the angle linearly, 
\begin{equation}
D_{\rm hom}^{(\rm CEP)}=D_0+\phi_{\rm CEP}^{(\rm LO)},\qquad
\eta_{\rm eff}^{(\rm CEP)}=\eta,
\label{eq:D_hom_cep}
\end{equation}where $D_0$ is the relative quadrature angle at zero LO CEP. In contrast to the nonlinear self-homodyne angle of Eq.~\eqref{eq:Delta_CEP}, $D_{\rm hom}$ is linear in the scanned phase, so $\Nhom$ is sinusoidal in the LO CEP when expressed in linear shot-noise units. Its extrema have the same form as Eq.~\eqref{eq:extrema_CEP}, and the inversion of Eq.~\eqref{eq:inversion} applies unchanged.

Figures~\ref{fig:noise_cep}(c) and \ref{fig:noise_cep}(d) compare the CEP-dependent, shot-noise-normalized difference variance for BHD. Figures~\ref{fig:noise_cep}(a) and \ref{fig:noise_cep}(c) show that increasing the squeezing strength $r$ deepens the squeezed minima and raises the anti-squeezed maxima. In the SHD case, increasing $r$ also makes the broad plateaus and sharp dips more pronounced. Decreasing the detection efficiency $\eta$ instead pulls both extrema toward the shot-noise limit at $0~\mathrm{dB}$, as loss introduces vacuum fluctuations [Figs.~\ref{fig:noise_cep}(b),(d)]. The two rows in Fig.~\ref{fig:noise_cep} differ in period. The pump CEP enters the self-homodyne angle through $\theta/2$, so $N_{\rm SHD}$ repeats every $2\pi$ in $\phi_{\rm CEP}^{(p)}$, whereas the LO CEP enters $D_{\rm hom}$ directly, so $\Nhom$ repeats every $\pi$ in $\phi_{\rm CEP}^{(\rm LO)}$.  The variances of the conjugate quadratures, which these scans do not access directly, are given in Appendix~\ref{app:conjugate}.

\section{ Delay-scan-based SHD and BHD}
\label{sec:delay}
\begin{figure*}[t]
  \centering
  \includegraphics[width=0.7\linewidth]{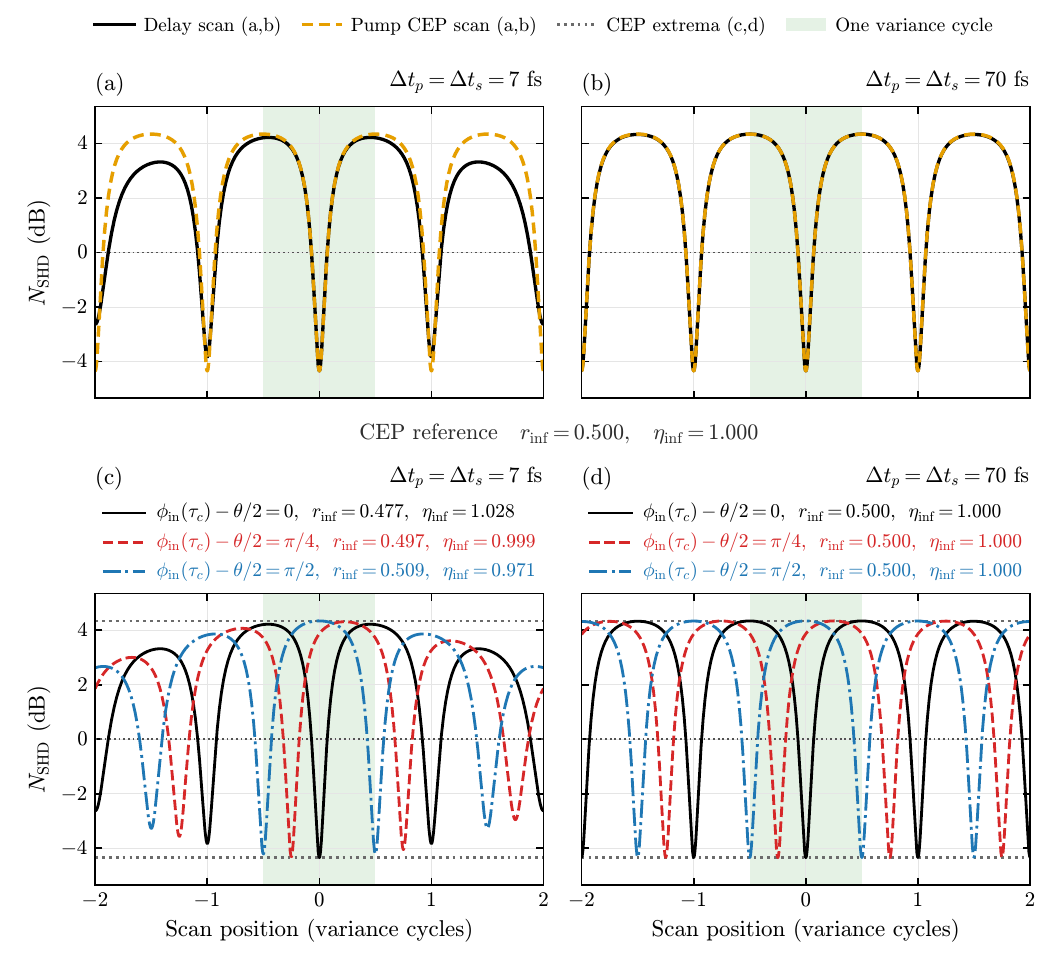}

  \caption{Shot-noise-normalized photon-number variance in SHD for scans of the pump CEP and pump--seed delay. The OPA employs a $20~\mu\mathrm{m}$ BBO crystal at $\lambda_s=1550~\mathrm{nm}$, with $\Delta t_p=\Delta t_s=7~\mathrm{fs}$ in (a,c) and $70~\mathrm{fs}$ in (b,d), $r_0=0.5$, and $\eta=1$. Panels (a,b) compare the pump-CEP scan (dashed yellow) and delay scan (solid black) for $\phi_{\rm in}(\tau_c)-\theta/2=0$. Panels (c,d) show delay scans for $\phi_{\rm in}(\tau_c)-\theta/2=0$, $\pi/4$, and $\pi/2$. The inferred squeezing strength $r_{\rm inf}$ and detection efficiency $\eta_{\rm inf}$ are obtained from Eq.~\eqref{eq:inversion} using the extrema within the green-shaded variance cycle centered at $\tau_c=\tau_{\rm gain}$ and compared with the corresponding CEP-scan values. Dotted gray lines indicate the CEP-scan extrema in (c,d) and the shot-noise level at $0~\mathrm{dB}$ in all panels.}
  \label{fig:delay_SH}
\end{figure*}

In this section, we consider scanning the pump--seed delay $\tau$ instead of the pump CEP and show that the two scans are not equivalent. Let $\tau_c$ denote the center of the delay scan. Since $\phi_{\rm in}(\tau)=\omega_s\tau+\phi_{\rm CEP}^{(s)}$ and
$\theta$ does not depend on $\tau$, the relative phase between the seed and the
squeezing axis becomes
\begin{equation}
\phi_{\rm in}(\tau)-\frac{\theta}{2}
=\left[\phi_{\rm in}(\tau_c)-\frac{\theta}{2}\right]+\omega_s(\tau-\tau_c),
\label{eq:x_delay}
\end{equation}
where $\omega_s(\tau-\tau_c)$ is the carrier-phase shift introduced by the change in pump--seed delay. The value at the scan center, $\phi_{\rm in}(\tau_c)-\theta/2=\omega_s\tau_c+\phi_{\rm CEP}^{(s)}
-\phi_{\rm CEP}^{(p)}/2+\pi/4$, is fixed by the pump--seed relative phase $\phi_{\rm CEP}^{(s)}-\phi_{\rm CEP}^{(p)}/2$. Unlike a CEP scan at fixed delay, a delay scan changes both the relative carrier phase and the temporal overlap of the pulse envelopes. For many-cycle pulses, the delay required to scan the relative phase is small compared with the pulse duration, so the corresponding change in overlap is negligible. In the few-cycle regime, however, this delay becomes comparable to the pulse duration and can appreciably change the effective squeezing strength.

\begin{figure*}[t]
  \centering
  \includegraphics[width=0.7\linewidth]{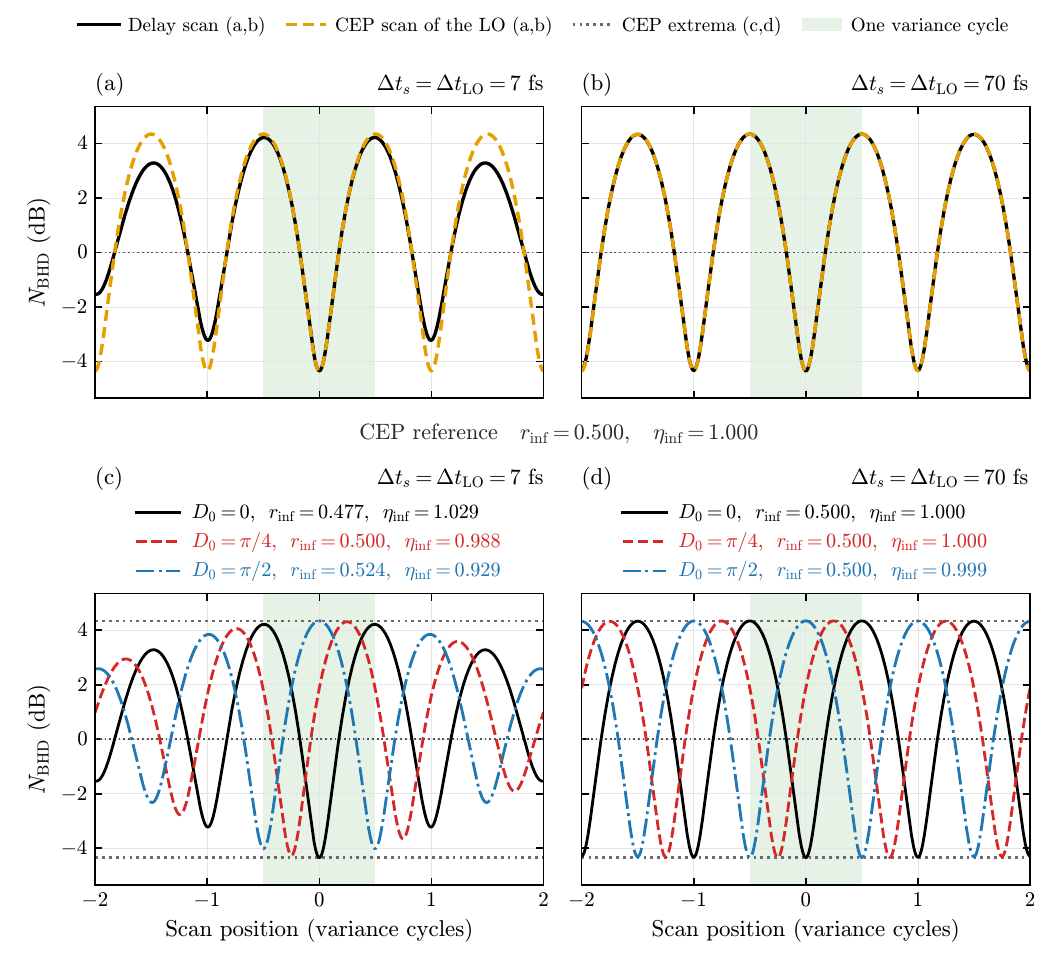}

  \caption{Shot-noise-normalized photon-number difference variance in BHD for scans of the CEP and delay of the external LO. The signal wavelength is $\lambda_s=1550~\mathrm{nm}$, with $\Delta t_s=\Delta t_{\rm LO}=7~\mathrm{fs}$ in (a,c) and $70~\mathrm{fs}$ in (b,d), $r_0=0.5$, and $\eta=1$. Panels (a,b) compare the CEP scan (dashed yellow) and delay scan (solid black) of the external LO for $D_0=0$. Panels (c,d) show delay scans for $D_0=0$, $\pi/4$, and $\pi/2$. The inferred squeezing strength $r_{\rm inf}$ and detection efficiency $\eta_{\rm inf}$ are obtained from Eq.~\eqref{eq:inversion} using the extrema within the green-shaded variance cycle centered at maximum LO--signal overlap, $\tau_{\rm LO}=0$, and compared with the corresponding CEP-scan values. Dotted gray lines indicate the CEP-scan extrema in (c,d) and the shot-noise level at $0~\mathrm{dB}$ in all panels.}
  \label{fig:delay_BHD}
\end{figure*}
Inside the nonlinear crystal, the GVM produces a temporal walk-off between the pump and seed pulses, so that the local pump--seed delay at propagation distance $z$ is $\tau(z)=\tau+\mathrm{GVM}\,z$. This walk-off is present in both CEP and delay scans. During a CEP scan, the entrance-face delay $\tau$ is fixed, so the delay profile $\tau(z)$, and hence the squeezing strength, remains unchanged throughout the scan. In contrast, during a delay scan $\tau$ itself is varied, which shifts this profile and makes the squeezing strength delay dependent. The effective pump--seed temporal overlap, and therefore the parametric gain, depends on the applied delay. For transform-limited Gaussian pulses, the time integral in Eq.~\eqref{eq:integrated_coupling_retarded} can be evaluated analytically. Up to a $\tau$-independent prefactor, the overlap accumulated through a crystal of length $L$ is then
\begin{equation}
F(\tau)
=
\int_0^L dz\,
\exp\!\left[
-4\ln 2\,\frac{\tau(z)^2}{2\Delta t_p^2+\Delta t_s^2}
\right].
\label{eq:F_tau}
\end{equation}

 For a uniform interaction along the crystal, the propagation-integrated overlap is maximal at $\tau_{\rm gain} \equiv  -(\mathrm{GVM}\ \times L)/2$, corresponding to pump--seed envelope coincidence at the crystal midpoint. Within the present model, the delay dependence of the squeezing strength follows the propagation-integrated overlap, $r_{\rm eff}(\tau)=2G(\tau)\propto F(\tau)$, from Eqs.~\eqref{eq:integrated_coupling_retarded} and \eqref{eq:F_tau}. Normalizing to a chosen reference delay $\tau_c$ gives 
\begin{equation}
r_{\rm eff}(\tau)
=
r_{\rm eff}( \tau_c)\,\frac{F(\tau)}{F( \tau_c)}.
\label{eq:r_eff}
\end{equation}
Replacing $r$ by $r_{\rm eff}(\tau)$ in Eq.~\eqref{eq:Delta_CEP}, with the relative
phase evaluated at delay $\tau$ through Eq.~\eqref{eq:x_delay}, gives the delay-scan self-homodyne angle
\begin{equation}
\Delta(\tau)
=\arg\!\left\{e^{-r_{\rm eff}(\tau)}\cos\psi(\tau)
+ie^{r_{\rm eff}(\tau)}\sin\psi(\tau)\right\},
\label{eq:Delta_delay}
\end{equation}
where $\psi(\tau)\equiv\left(\phi_{\rm in}-\theta/2\right)\big|_{\tau_c}+\omega_s(\tau-\tau_c)$
is the relative phase of Eq.~\eqref{eq:x_delay}. Using $r=r_{\rm eff}(\tau)$ and $\Delta=\Delta(\tau)$ in Eq.~\eqref{eq:N_SNL_eta} gives the delay-scan-based, shot-noise-normalized photon-number variance,
\begin{equation}
\begin{aligned}
N_{\rm SHD}(\tau)
=(1-\eta)+\eta\Big[
&e^{-2r_{\rm eff}(\tau)}\cos^2\Delta(\tau)\\
&+e^{2r_{\rm eff}(\tau)}\sin^2\Delta(\tau)\Big].
\end{aligned}
\label{eq:N_SNL_delay}
\end{equation}

Figures~\ref{fig:delay_SH} and \ref{fig:delay_BHD} compare CEP-scan-based and delay-scan-based retrieval of  photon-number variance from SHD and BHD, respectively. In both figures, panels (a,c) consider $7~\mathrm{fs}$ pulses and panels (b,d) consider $70~\mathrm{fs}$ pulses, respectively. For SHD, the pump and seed have equal FWHM pulse durations, $\Delta t_p=\Delta t_s$; for BHD, the LO pulse duration is matched to the signal, $\Delta t_{\rm LO}=\Delta t_s$. The self-homodyne calculations assume a $20~\mu\mathrm{m}$ BBO crystal in the OPA, and all calculations use a signal central wavelength of $1550~\mathrm{nm}$, $\eta=1$, and a squeezing strength $r_{\rm eff}(\tau_c)=r_0=0.5$ at the scan center. This wavelength is chosen because type-I BBO is nearly group-velocity matched there, with $\mathrm{GVM}\approx4.7~\mathrm{fs/mm}$ from the Sellmeier equations of Ref.~\cite{Tamosauskas2018}, giving a walk-off of only $\sim\!0.1~\mathrm{fs}$ across the crystal. The pump and seed envelopes therefore remain overlapped as they propagate. The bias reflects the change in pulse overlap alone, and the results are essentially independent of the exact crystal length. The thickness $20~\mu\mathrm{m}$ represents a common choice of thin crystal length used for few-cycle parametric amplification. 

In panels (a,b), the dashed yellow curves denote pump-CEP scans in Fig.~\ref{fig:delay_SH} and LO-CEP scans in Fig.~\ref{fig:delay_BHD}, performed at fixed delay and therefore at fixed temporal overlap, whereas the solid black curves denote delay scans. The horizontal coordinate counts photon-number variance cycles from the center of each scan, where one cycle is a shift of $\pi$ in $\phi_{\rm in}-\theta/2$ for SHD and in $D_{\rm hom}$ for BHD. A delay scan produces this shift through the carrier phase, $\omega_s(\tau-\tau_c)$ or $\omega_s\tau_{\rm LO}$, so one photon-number variance cycle corresponds to one half of an optical cycle, $2.59~\mathrm{fs}$ at 1550 nm, whereas the pump-CEP scan requires a change of $2\pi$ in $\phi_{\rm CEP}^{(p)}$ and the LO-CEP scan a change of $\pi$ in $\phi_{\rm CEP}^{(\rm LO)}$. In Fig.~\ref{fig:delay_SH} the green shaded region marks one variance cycle centered at $\tau_c=\tau_{\rm gain}$, where the pump and seed envelopes coincide at the crystal length midpoint and $F(\tau)$ is maximal; in Fig.~\ref{fig:delay_BHD}, it is centered at zero LO--signal delay, where the LO--signal overlap is maximal.

In panels (a,b), we choose $\phi_{\rm in}(\tau_c)-\theta/2=0$ and $D_0=0$, so that each center of the window corresponds to the squeezed quadrature and the squeezing minima of the delay and CEP scans coincide. This coincidence depends on the chosen relative phases, since maximum temporal overlap does not by itself select the squeezed quadrature. Away from the window center, the delay-scan maxima and minima both move toward the shot-noise limit, relative to the CEP scan. In SHD, $r_{\rm eff}(\tau)$ varies during the pump--seed delay scan, so successive extrema do not need to correspond to the same squeezing strength. In BHD, the pump--seed delay and actual squeezing strength remain fixed, while scanning the LO--signal delay changes the temporal overlap and effective detection efficiency--- assuming a constant efficiency in this case can bias the inferred squeezing strength. By contrast, CEP scans preserve the relevant temporal overlap, allowing the squeezed and anti-squeezed quadrature variances to be measured at fixed squeezing strength and effective detection efficiency.

Panels (c,d) repeat the delay scan for $\phi_{\rm in}(\tau_c)-\theta/2$ and $D_0 = $ $0$, $\pi/4$, and $\pi/2$. These values are set by the pump--seed relative phase in SHD and by the LO--pump relative phase in BHD, and are generally not known in an experiment. For each curve, $r_{\rm inf}$ is retrieved from Eq.~\eqref{eq:inversion} using the extrema within the green-shaded variance cycle. Its deviation from $r_0$ depends on which extremum lies at the window center. When a squeezed minimum lies at the center, the anti-squeezed maxima are recorded at reduced overlap and $r_{\rm inf}<r_0$. When an anti-squeezed maximum lies at the center, the squeezed minima are recorded at reduced overlap and $r_{\rm inf}>r_0$, since Eq.~\eqref{eq:inversion} attributes the shallower minima to loss and compensates with a larger squeezing strength. In contrast, the CEP scans return $r_0$ for every relative phase. For certain scan-center phases, the inferred detection efficiency obtained from delay scans even exceeds unity, as shown in Figs.~\ref{fig:delay_SH} and ~\ref{fig:delay_BHD}. These unphysical results reflect the breakdown of the assumption underlying Eq.~\eqref{eq:inversion} that both the noise extrema correspond to the same squeezing strength and effective detection efficiency. During a delay scan, the squeezing
strength varies in SHD, whereas the effective detection efficiency varies in BHD.

The magnitude of this distortion depends on the pulse duration through the sensitivity of the temporal overlap to small changes in delay. The contrast between the left and right columns of Figs.~\ref{fig:delay_SH} and \ref{fig:delay_BHD} makes this dependence particularly clear. For $7~\mathrm{fs}$ pulses, the delay required to cover one complete variance cycle, $2.59~\mathrm{fs}$, is a substantial fraction of the pulse duration. At the edges of the green window, $r_{\rm eff}(\tau)$ is already reduced by about $3\%$ and the LO--signal overlap by about $5\%$, and one full variance cycle from the center these reductions grow to $12\%$ and $17\%$. The retrieved squeezing strength consequently ranges from $0.48$ to $0.51$ in SHD and from $0.48$ to $0.52$ in BHD, depending on the relative phase. For $70~\mathrm{fs}$ pulses, the same delay represents a much smaller fraction of the pulse duration, the delay traces in panel (b) of each figure coincide with the CEP traces, and all relative phases return $r_{\rm inf}=0.50$. In the limit of large positive or negative delay, the relevant temporal overlap vanishes and the shot-noise-normalized photon-number variance approaches unity in both detection methods. Appendix~\ref{sec:bias_magnitude} quantifies the worst-case error as a function of the pump duration (Fig.~\ref{fig:delay_bias}).  Lastly, we note that our analysis uses a single-mode description in the bright-seed limit. We leave the extension to multimode squeezed coherent states in ultrafast OPAs for future work.

\section{Conclusion}
\label{sec:conclusion}

In this theoretical work, we have presented a CEP-controlled SHD method for determining the squeezing strength and detection efficiency in a coherently seeded, degenerate traveling-wave, ultrafast OPA. Motivated by the difficulty of mode matching an external LO to ultrashort pulses, we have focused on SHD, where the output mean field serves as an internal phase reference. Since this reference evolves through the same parametric interaction that generates the squeezing, we have explicitly accounted for the phase-sensitive evolution of the output displacement in deriving the SHD signal. Although the self-homodyne angle varies nonlinearly with the pump CEP, a full scan resolves both the squeezed and anti-squeezed noise extrema at fixed squeezing strength, permitting retrieval of the squeezing strength and detection efficiency in closed form.

Our analysis further establishes an advantage of CEP control over delay scanning that applies to both SHD and BHD. In SHD, scanning the pump–seed delay modifies both the relative phase and the envelope overlap, altering the squeezing strength throughout the scan and biasing the inferred squeezing strength and detection efficiency. This bias is negligible for long pulses and increases to a few percent as the pulses approach the few-cycle regime. A parallel distinction governs BHD: even for a properly mode-matched external LO, delay scanning alters the LO–signal overlap and effective detection efficiency, biasing the inferred squeezing strength when efficiency is treated as constant, while scanning the CEP of an LO preserves both quantities. CEP-based phase control thus provides a fixed-overlap approach for the quantitative characterization of ultrashort squeezed coherent states, opening avenues for future ultrafast quantum optics applications.

\begin{acknowledgments}
This work is supported by the U.S.\ Air Force Office of Scientific
Research (AFOSR), grant no.\ FA9550-23-1-0234. Several AI tools (including ChatGPT Sol and Astra, Google Gemini, Claude Fable and Opus, open-sourced Gemma4 and GLM) were used in the conduct of this research and in the preparation of this manuscript. These tools provided assistance with grammar and language enhancement, literature synthesis and survey, numerical analysis and simulations, and mathematical derivations. Also, AI was used to facilitate the implementation of third-party libraries and tools, including SymPy, NumPy, QuGIT, QuTiP, and Mathematica. All derivations, numerical results, and references were independently verified by the authors.
\end{acknowledgments}

\appendix

\section{CEP dependence beyond the rotating-wave approximation (RWA)}
\label{app:beyond_rwa}

Without the RWA, the interaction-picture evolution generated by the full Hamiltonian $\hat H_I$ of Eq.~\eqref{eq:HI_full} is
\begin{equation}
\hat U_I(t,t_i)
=
\mathcal T
\exp\!\left[
-\frac{i}{\hbar}
\int_{t_i}^{t}dt'\,\hat H_I(t')
\right],
\end{equation}
where $\mathcal T$ denotes time ordering, required because $\hat H_I(t)$ generally does not commute with itself at different times. Rather than constructing this operator explicitly, we calculate its action on the signal mode. Because the Hamiltonian is quadratic, the transformed operator remains linear in $\hat a$ and $\hat a^\dagger$:
\begin{equation}
\hat a(t)
\equiv
\hat U_I^\dagger(t,t_i)\hat a\hat U_I(t,t_i)
=
u(t)\hat a+v(t)\hat a^\dagger .
\label{eq:nonrwa_mode_evolution}
\end{equation}
Since $D(t)$ in Eq.~\eqref{eq:HI_full} is real, $\hat H_I$ is Hermitian and Eq.~\eqref{eq:nonrwa_mode_evolution}
obeys the Heisenberg equation
\begin{equation}
\dot{\hat a}(t)
=\frac{i}{\hbar}\hat U_I^\dagger[\hat H_I(t),\hat a]\hat U_I
=2iD\,\hat a(t)+2iB\,\hat a^\dagger(t).
\end{equation}
Equating the coefficients of $\hat a$ and $\hat a^\dagger$ gives
\begin{equation}
\begin{aligned}
\dot u &= 2iDu+2iBv^*,\\
\dot v &= 2iDv+2iBu^*,
\end{aligned}
\qquad
u(t_i)=1,\quad v(t_i)=0.
\label{eq:nonrwa_uv}
\end{equation}
The initial conditions describe the mode before the interaction. These equations retain time ordering and preserve $|u|^2-|v|^2=1$.

The output squeezing parameters follow from the quadrature variance, without assuming that $\hat U_I$ is a pure squeezing operator. For a coherent input and the quadrature $\hat X_\varphi= \frac{1}{2}(\hat a_{\rm out}e^{-i\varphi}
+\hat a_{\rm out}^\dagger e^{i\varphi})$, normalized as in the main text, the variance is
\begin{equation}
V(\varphi)
=
\frac{1}{4}
\left[
|u|^2+|v|^2
+2\operatorname{Re}\!\left(uv e^{-2i\varphi}\right)
\right],
\label{eq:nonrwa_variance}
\end{equation}
where $u$ and $v$ are evaluated after the interaction. Its minimum occurs when the last term is most negative, giving
\begin{equation}
V_{\min}
=
\frac{1}{4}(|u|-|v|)^2,
\qquad
2\varphi_{\min}=\arg(-uv)\pmod{2\pi}.
\end{equation}
Comparison with the squeezed-state variance $V_{\min}=e^{-2r}/4$ [cf.\ Eq.~\eqref{eq:Xvar}], together with $|u|^2-|v|^2=1$, therefore yields
\begin{equation}
r=\operatorname{asinh}|v|,
\qquad
\theta=\arg(-uv)\pmod{2\pi}.
\label{eq:nonrwa_r_theta}
\end{equation}
Thus, $r$ specifies the noise-ellipse eccentricity and $\theta/2$ its squeezed-quadrature orientation in the chosen phase reference.

For the numerical comparison, we retain the longitudinal phases of the nonresonant terms. Define
\begin{equation}
\begin{split}
g_q(t;\tau)
={}&
\mathcal E_s^2
\int_0^L dz\,\kappa(z)\,e^{iqz}
A_p\!\left(t-\frac{z}{v_{g,p}}\right)\\
&\times
\left|
f_s\!\left(t-\tau-\frac{z}{v_{g,s}}\right)
\right|^2 .
\end{split}
\label{eq:gq}
\end{equation}
At $\omega_p=2\omega_s$ and $k_p=2k_s$, the coefficients in Eq.~\eqref{eq:HI_full} are
\begin{align}
B(t;\tau)
={}&
e^{i\phi_p}g_{q=0}(t;\tau)
\nonumber\\
&+
e^{i(2\omega_pt-\phi_p)}
g_{q=-2k_p}(t;\tau),
\label{eq:B_coeff}\\
D(t;\tau)
={}&
2\operatorname{Re}\!\left[
e^{-i\omega_pt+i\phi_p}g_{q=k_p}(t;\tau)
\right],
\label{eq:D_coeff}
\end{align}
where $\phi_p=\phi_{\rm CEP}^{(p)}$. Here $g_{q=0}$ is the resonant coupling used in the main text, Eq.~\eqref{eq:instantaneous_coupling}. The first term of $B$ is the resonant pair term retained in the RWA, and the second is its counter-rotating part. The term proportional to $D$ conserves the signal photon number and generates a rotation in phase space, while its constant part contributes only a global phase. The nonresonant terms have different temporal and longitudinal phases, so changing CEP need not produce only a rotation of the noise ellipse.

We integrate Eq.~\eqref{eq:nonrwa_uv} separately for each pump CEP and obtain $r$ and $\theta$ from Eq.~\eqref{eq:nonrwa_r_theta}. For a uniform $20~\mu{\rm m}$ BBO crystal, $\lambda_p=775$~nm,
and equal pump and seed intensity FWHM durations of $7$~fs, the delay is fixed at maximum envelope overlap. The overall coupling is calibrated once to give $r(\phi_p=0)=0.5$ and is then held fixed throughout the
scan. The converged numerical comparison gives, conservatively,
\begin{equation}
\max_{\phi_p}
\frac{|r(\phi_p)-r(0)|}{r(0)}
<10^{-8}.
\end{equation}
The corresponding full-versus-RWA SHD noise difference is below $2\times10^{-7}$ in linear shot-noise units for $\eta=1$, including changes in both strength and phase. These results support the RWA for the stated parameters within the fixed-mode, fixed-envelope model.

\section{BHD under LO-CEP and LO-delay scans}
\label{app:bhd}
Let $\hat a$ denote the prepared signal mode and $\hat b$ the incident LO mode. The LO is in a coherent state $\lvert\beta_{\rm in}\rangle$, independent of the signal, with $\langle\hat b\rangle=\beta_{\rm in}=\beta_0 e^{i\Phi_{\rm LO}}$. Here, $\beta_0=|\beta_{\rm in}|$ and $\Phi_{\rm LO}$ is the LO phase before the beam splitter. Taking the signal envelope center as $t=0$, we denote the incident LO phase at zero delay and at the reference LO CEP by $\Phi_{\rm LO,0}$. The mean positive-frequency field of the incoming LO at this reference setting is
\begin{equation}
\langle\hat E_{\rm LO}^{(+)}(t;0)\rangle
\propto \beta_0 f_{\rm LO}(t)e^{-i\omega_s t+i\Phi_{\rm LO,0}},
\label{eq:app_hom_input_LO}
\end{equation}
where $f_{\rm LO}(t)$ is the normalized temporal envelope, with $\int dt\,|f_{\rm LO}(t)|^2=1$. We assume matched spatial and polarization modes, perfect temporal mode matching at the reference setting, and pulse-integrated detection. The signal squeezing strength $r_0$, squeezing-axis angle $\theta/2$, displacement, and temporal envelope remain fixed during both LO scans.

In a symmetric 50:50 beam-splitter phase convention, the output operators at detectors $D_1$ and $D_2$ are
\begin{equation}
\hat c_1=\frac{\hat a+i\hat b}{\sqrt2},
\qquad
\hat c_2=\frac{i\hat a+\hat b}{\sqrt2}.
\label{eq:app_hom_beamsplitter}
\end{equation}
Each output contains one transmitted and one reflected field, with the factor $i$ representing the fixed phase shift on reflection. Defining $\hat n_j=\hat c_j^\dagger\hat c_j$, the separate signal- and LO-intensity terms cancel in the difference, giving
\begin{equation}
\hat n_-\equiv\hat n_1-\hat n_2
=i\hat a^\dagger\hat b-i\hat b^\dagger\hat a.
\label{eq:app_hom_difference}
\end{equation}

To identify the strong-LO approximation, write $\hat b=\beta_{\rm in}+\delta\hat b$, where $\langle\delta\hat b\rangle=0$. Defining $\beta=i\beta_{\rm in}=\beta_0 e^{i\phi_{\rm LO}}$ absorbs the fixed reflection phase into the quadrature-reference phase, $\phi_{\rm LO}=\Phi_{\rm LO}+\pi/2$. At the reference setting, $\phi_{\rm LO,0}=\Phi_{\rm LO,0}+\pi/2$. The difference can then be written exactly as
\begin{equation}
\begin{aligned}
\hat n_-&=2\beta_0\hat X_{\phi_{\rm LO}}+\hat R,\\
\hat R&=i\hat a^\dagger\delta\hat b-i\delta\hat b^\dagger\hat a.
\end{aligned}
\label{eq:app_hom_LO_fluctuations}
\end{equation}
For a coherent LO, $\delta\hat b$ contains vacuum fluctuations, with $\langle\delta\hat b^\dagger\delta\hat b\rangle=0$, $\langle\delta\hat b\,\delta\hat b^\dagger\rangle=1$, and $\langle(\delta\hat b)^2\rangle=0$. These give $\langle\hat R\rangle=0$, $\operatorname{Var}(\hat R)=\langle\hat n_s\rangle$, and zero covariance between $\hat R$ and the signal-quadrature term, where $\hat n_s=\hat a^\dagger\hat a$. Thus, before detection losses,
\begin{equation}
\operatorname{Var}(\hat n_-)
=4\beta_0^2\operatorname{Var}(\hat X_{\phi_{\rm LO}})
+\langle\hat n_s\rangle.
\label{eq:app_hom_finite_LO_variance}
\end{equation}
The LO-fluctuation contribution can therefore be neglected when $4\beta_0^2\operatorname{Var}(\hat X_{\phi_{\rm LO}})\gg\langle\hat n_s\rangle$. Since the smallest quadrature variance is $e^{-2r_0}/4$, a sufficient condition throughout the scan is
\begin{equation}
\beta_0^2e^{-2r_0}\gg\langle\hat n_s\rangle
=|\alpha_{\rm out}|^2+\sinh^2r_0.
\label{eq:app_hom_strong_LO_condition}
\end{equation}
Under this condition, $\hat n_-\simeq2\beta_0\hat X_{\phi_{\rm LO}}$, recovering Eq.~\eqref{eq:hom_difference}. The interference mean is generally nonzero and is subtracted when evaluating the noise variance. The angle between the LO-selected quadrature and the fixed squeezing axis is
\begin{equation}
D_{\rm hom}\equiv\phi_{\rm LO}-\frac{\theta}{2}.
\label{eq:app_hom_relative_angle}
\end{equation}
This is analogous to the self-homodyne angle $\Delta=\phi_{\rm out}-\theta/2$ of Eq.~\eqref{eq:Delta_CEP}, with the independently controlled LO phase replacing the output displacement phase. At zero delay and at the reference LO CEP, its value is $D_0\equiv\phi_{\rm LO,0}-\theta/2$.

We now delay the incoming LO while keeping the signal preparation fixed. Let $\tau_{\rm LO}>0$ denote an LO arriving after the signal. At fixed LO CEP, shifting the entire pulse gives
\begin{equation}
\begin{split}
\langle\hat E_{\rm LO}^{(+)}(t;\tau_{\rm LO})\rangle
&\propto \beta_0 f_{\rm LO}(t-\tau_{\rm LO})\\
&\quad\times e^{-i\omega_s(t-\tau_{\rm LO})+i\Phi_{\rm LO,0}}.
\end{split}
\label{eq:app_hom_delayed_LO}
\end{equation}
Since $e^{-i\omega_s(t-\tau_{\rm LO})}=e^{-i\omega_s t}e^{i\omega_s\tau_{\rm LO}}$, the incident LO phase relative to the fixed signal changes by $\omega_s\tau_{\rm LO}$. The fixed reflection offset remains $\pi/2$, so the quadrature-reference phase is
\begin{equation}
\begin{aligned}
\phi_{\rm LO}(\tau_{\rm LO})
&=\Phi_{\rm LO,0}+\omega_s\tau_{\rm LO}+\pi/2\\
&=\phi_{\rm LO,0}+\omega_s\tau_{\rm LO}.
\end{aligned}
\label{eq:app_hom_delayed_phase}
\end{equation}
Because the squeezing axis remains fixed, the relative quadrature angle therefore becomes
\begin{equation}
\begin{aligned}
D_{\rm hom}(\tau_{\rm LO})
&=\phi_{\rm LO}(\tau_{\rm LO})-\frac{\theta}{2}\\
&=\left(\phi_{\rm LO,0}-\frac{\theta}{2}\right)+\omega_s\tau_{\rm LO}\\
&=D_0+\omega_s\tau_{\rm LO}.
\end{aligned}
\label{eq:app_D_hom}
\end{equation}
The delay changes the LO phase relative to the signal while preserving the LO CEP relative to its own envelope, since the carrier and envelope are shifted together. The delay also changes the temporal overlap between the LO and the signal mode. With pulse-integrated detection, the LO selects the temporal mode $f_{\rm LO}(t-\tau_{\rm LO})$, whose overlap with the signal mode $f_s(t)$ is
\begin{equation}
\gamma(\tau_{\rm LO})
=\int_{-\infty}^{+\infty}dt\,f_{\rm LO}^*(t-\tau_{\rm LO})\,f_s(t).
\label{eq:app_hom_overlap}
\end{equation}
The detected mode therefore contains the signal mode with weight $|\gamma|^2$ and, within the single-mode description, vacuum with weight $1-|\gamma|^2$. This acts as an additional loss, so that the effective detection efficiency in Eq.~\eqref{eq:N_hom} is
\begin{equation}
\eta_{\rm eff}(\tau_{\rm LO})=\eta\,|\gamma(\tau_{\rm LO})|^2 .
\label{eq:app_hom_eta_eff}
\end{equation}
For transform-limited Gaussian envelopes with intensity FWHM durations $\Delta t_s$ and $\Delta t_{\rm LO}$, $\gamma$ is real and
\begin{equation}
\begin{split}
|\gamma(\tau_{\rm LO})|^2
={}&\frac{2\Delta t_s\Delta t_{\rm LO}}{\Delta t_s^2+\Delta t_{\rm LO}^2}\\
&\times\exp\!\left[-\frac{4\ln2\,\tau_{\rm LO}^2}{\Delta t_s^2+\Delta t_{\rm LO}^2}\right],
\end{split}
\label{eq:app_hom_overlap_gauss}
\end{equation}
which equals unity at zero delay for matched durations. An LO-delay scan is thus described by Eq.~\eqref{eq:N_hom} with $D_{\rm hom}(\tau_{\rm LO})$ from Eq.~\eqref{eq:app_D_hom} and $\eta_{\rm eff}(\tau_{\rm LO})$ from Eq.~\eqref{eq:app_hom_eta_eff}.

An LO-CEP shift, by contrast, multiplies the LO field by a constant phase factor and leaves its envelope unchanged. It therefore shifts the quadrature-reference phase, $D_{\rm hom}=D_0+\phi_{\rm CEP}^{(\rm LO)}$, without changing $\gamma$, which gives Eq.~\eqref{eq:D_hom_cep}.

\section{Magnitude of the delay-scan bias}
\label{sec:bias_magnitude}
\begin{figure}[t]
  \includegraphics[width=1\columnwidth]{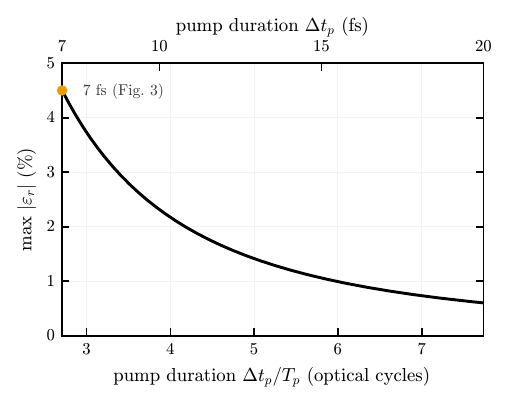}
  \caption{\label{fig:delay_bias}
Maximum fractional error $|\varepsilon_r|$, with $\varepsilon_r=(r_{\mathrm{inf}}-r_0)/r_0$, in the squeezing strength retrieved from a delay scan via the constant-$r$ inversion [Eq.~\eqref{eq:inversion}], maximized over the scan-center phase $\phi_{\rm in}(\tau_c)-\theta/2$, versus pump duration in pump optical cycles $\Delta t_p/T_p$ (lower axis) and in femtoseconds (upper axis). The parameters are those of Fig.~\ref{fig:delay_SH}: a delay scan centered at $\tau_c=\tau_{\rm gain}$ in a $20\,\mu$m BBO crystal at $\lambda_s=1550$~nm, where near group-velocity matching makes the result independent of crystal length, with $\Delta t_s=\Delta t_p$ and $r_0=0.5$. The marker indicates the $7$~fs case of Fig.~\ref{fig:delay_SH}. The error is independent of $\eta$, which cancels in Eq.~\eqref{eq:inversion}.}
\end{figure}

Section~\ref{sec:delay} establishes that a delay scan couples the relative phase to the temporal overlap; we now ask how large the resulting error in the retrieved squeezing strength is, and what sets it. We quantify it through the fractional error $\varepsilon_r \equiv (r_{\mathrm{inf}}-r_0)/r_0$, with $r_0=r_{\rm eff}(\tau_c)$, incurred when the constant-$r$ inversion, Eq.~\eqref{eq:inversion}, is applied to a delay scan whose effective squeezing strength varies as $r_{\mathrm{eff}}(\tau)$. Figure~\ref{fig:delay_bias} shows $|\varepsilon_r|$, maximized over the scan-center phase $\phi_{\rm in}(\tau_c)-\theta/2$, for a delay scan centered at $\tau_c=\tau_{\rm gain}$, as a function of the pump duration, expressed both in femtoseconds and in pump optical cycles $\Delta t_p/T_p$, where $T_p = 2\pi/\omega_p$ is the pump optical period.

We evaluated the delay-scan error at $\lambda_s=1550$~nm and a $20\,\mu$m BBO crystal, with equal pump and seed durations and $r_0=0.5$, as in Fig.~\ref{fig:delay_SH}. Within the present model, the CEP-scan error vanishes identically. Both extrema are recorded at fixed overlap and hence at a single value of $r$, so the constant-$r$ inversion is exact regardless of pulse shape, crystal length, or group-velocity mismatch. The delay-scan error, by contrast, grows as the pump is shortened, from $0.6\%$ at $20$~fs to $4.5\%$ at $7$~fs, because a shorter pulse requires a larger fractional change in overlap to scan the phase. The $7$~fs value corresponds to $r_{\rm inf}=0.48$ in Fig.~\ref{fig:delay_SH}(c). We do not consider shorter pulses, for which the seed would contain less than about one optical cycle and the envelope description would no longer apply.

These results highlight the essential distinction between delay and CEP as phase-control parameters. A delay scan couples the desired change in optical phase to an unavoidable change in temporal overlap, with the effect becoming increasingly important in the few-cycle regime. A CEP scan instead provides phase control at fixed pulse timing, allowing the quadrature angle to be varied while preserving the interaction strength. This separation of phase control from temporal overlap is the central distinction of CEP-based SHD for few-cycle parametric squeezing.

\begin{figure}[b]
\centering
\includegraphics[width=\columnwidth]{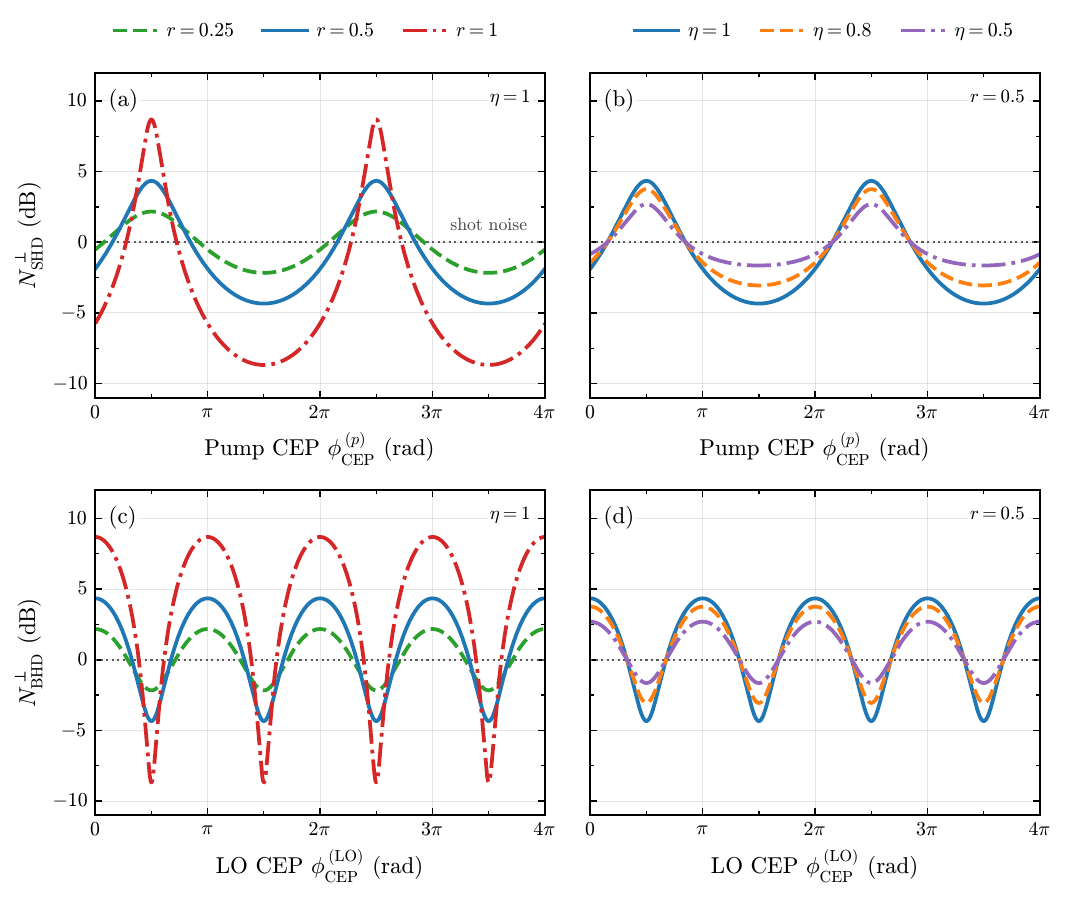}
\caption{Photon-number variances of the quadratures orthogonal to those in Fig.~\ref{fig:noise_cep}. The top row uses $\Delta+\pi/2$ during a pump CEP scan of the SHD; the bottom row uses $D_{\rm hom}+\pi/2$ during an LO CEP scan in BHD. Panels (a),(c) show $r=0.25$, $0.5$, and $1$ at $\eta=1$; panels (b),(d) show $\eta=0.5$, $0.8$, and $1$ at $r=0.5$. The phase settings are the same as those used in Fig.~\ref{fig:noise_cep}. In all panels, the dotted line marks the shot-noise level.}
\label{fig:noise_cep_conjugate}
\end{figure}

\section{Orthogonal conjugate-quadrature variances}
\label{app:conjugate}

Direct detection probes the amplitude quadrature of the output, that is, the quadrature in phase with the mean field (photon number or intensity), at angle $\Delta$ from the squeezing axis. The orthogonal conjugate (that is, phase quadrature in the linearized sense) lies at $\Delta+\pi/2$, and its shot-noise-normalized variance follows from Eq.~\eqref{eq:N_SNL_eta} with $\Delta\to\Delta+\pi/2$,
\begin{equation}
N_{\rm SHD}^{\perp}=(1-\eta)+\eta\left(e^{-2r}\sin^2\Delta+e^{2r}\cos^2\Delta\right).
\label{eq:N_conj}
\end{equation}

The corresponding expression for BHD is Eq.~\eqref{eq:N_hom} with $D_{\rm hom}\to D_{\rm hom}+\pi/2$. Figure~\ref{fig:noise_cep_conjugate} shows both for the parameters of Fig.~\ref{fig:noise_cep}. 

We note that photon-number operator, which is quadratic in the quadratures, has no canonical conjugate quadrature. Its conjugate variable is optical phase (not a linear field quadrature), and even a true self-adjoint phase operator does not exist on the full Fock space. Therefore, in rigorous quantum optics, phase is therefore treated using Susskind–Glogower sine/cosine operators, the Pegg–Barnett Hermitian phase operator, etc. Only in the bright-field (linearized; with a large mean field) limit does an orthogonal field quadrature, the phase quadrature, act as the effective conjugate to photon-number operator.

The "phase" quadrature variance traces of SHD, as shown in Fig. \ref{fig:noise_cep_conjugate}, are complementary to those of Fig.~\ref{fig:noise_cep}. Where the amplitude quadrature is squeezed, as in the narrow dips of Fig.~\ref{fig:noise_cep}(a), the phase quadrature is anti-squeezed, as in Fig. \ref{fig:noise_cep_conjugate}(a), and over the broad plateaus the output is phase squeezed---this is a distinct feature in contrast to BHD [Fig. \ref{fig:noise_cep_conjugate}(c)]. A pump-CEP scan therefore switches the output between amplitude squeezing and phase squeezing. For $\eta=1$ the two variances satisfy $N_{\rm SH}N_{\rm SH}^{\perp}=1+\sinh^2(2r)\sin^2(2\Delta)$, so the output is a minimum-uncertainty state in these two quadratures only at the extrema of the scan. Note that the phase quadrature is not accessible to direct photon-number (intensity) measurement using a single photodetector; measuring it requires an external LO.

\bibliographystyle{apsrev4-1}  
\bibliography{refs}
\end{document}